\RequirePackage{iftex}
\ifPDFTeX
  \pdfoutput=1\relax
\fi
\documentclass[letterpaper,10pt]{article}
\ifXeTeX
  \usepackage[T1]{fontenc}
\fi
\usepackage{opticameet3}
\usepackage{cite}
\usepackage{amsmath,amssymb}
\usepackage{graphicx}
\usepackage{xcolor}
\usepackage{caption}
\usepackage{booktabs}
\usepackage{tabularx}
\usepackage[colorlinks=true,bookmarks=false,linkcolor=blue,citecolor=blue,urlcolor=blue]{hyperref}
\newcommand{\lone}{$\lambda_1$}\newcommand{\ltwo}{$\lambda_2$}

\begin{document}
\vspace{-6mm}
\title{Intelligent Sensing-Aware Network Control: Joint Orchestration of SOP and DAS Monitoring in a ROADM Mesh Network}

\vspace{-6mm}
\author{Tian Tian\textsuperscript{(1)},
Agastya Raj\textsuperscript{(1)},
Devika Dass\textsuperscript{(1)},\\
Pardis Yavari\textsuperscript{(1)},
Steinar Bjørnstad\textsuperscript{(2)},
Marco Ruffini\textsuperscript{(1)}}
\vspace{-1mm}
\address{\textsuperscript{(1)}School of Computer Science and Statistics, IRIS Research Group, Trinity College Dublin, Ireland\protect\\\textsuperscript{(2)} Tampnet AS, Stavanger, Norway}
\email{tianti@tcd.ie}

\vspace{-7mm}
\begin{abstract}
We demonstrate sensing-aware control of a four-ROADM mesh, combining SOP monitoring, shared DAS and link telemetry. A typed decision model coordinates sensing assignments with lightpath protection and restoration, with execution feedback informing subsequent decisions.
\end{abstract}
\vspace{-1mm}

\section{Overview}
Optical fiber sensing gives network operators access to physical activity along their infrastructure, including potential threats such as excavation, construction and cable handling. These events typically become visible in conventional transmission telemetry only when service degrades, while fiber sensing can provide early warning by detecting the underlying disturbances~\cite{icon}. State-of-polarization (SOP) monitoring and distributed acoustic sensing (DAS) provide complementary observations: SOP monitoring reveals which lightpath is disturbed, while DAS locates the disturbance along the fiber. Recent work has used polarization sensing to trigger area-focused DAS measurements~\cite{wang}, while field demonstrations have used a DAS alert to switch a channel to a backup route~\cite{huang} and an SOP alarm to switch a service to a protection path~\cite{ambrosoneofc,ambrosoneecoc}. However, each relies on a single sensor and a predefined switching action; SOP, DAS and lightpath control have not yet been orchestrated together within one intelligent control plane. More recently, a large language model (LLM)-based orchestrator has combined SOP and DAS observations with communication diagnosis to determine whether a network response is needed~\cite{zhao}, but on a single link. These developments bring fiber sensing into network operation, where the central question becomes how to allocate shared sensing resources and coordinate sensing with network control.

Detecting a physical disturbance does not by itself determine the required network response. The urgency of protection depends on the condition of the affected lightpath, while identifying and locating the disturbance may require further measurement. These decisions become coupled when sensing resources are shared across a reconfigurable network. Assigning the DAS interrogator to one route limits its availability elsewhere, and a vulnerable lightpath may require protection before detailed sensing becomes available. The controller must therefore coordinate where to assign sensing resources and when to act on the observations already available. An early-warning trigger generated by SOP sensing complements DAS, indicating the path of the disturbance while DAS localizes the event.

\begin{figure}[!b]
\centering
\includegraphics[width=\textwidth]{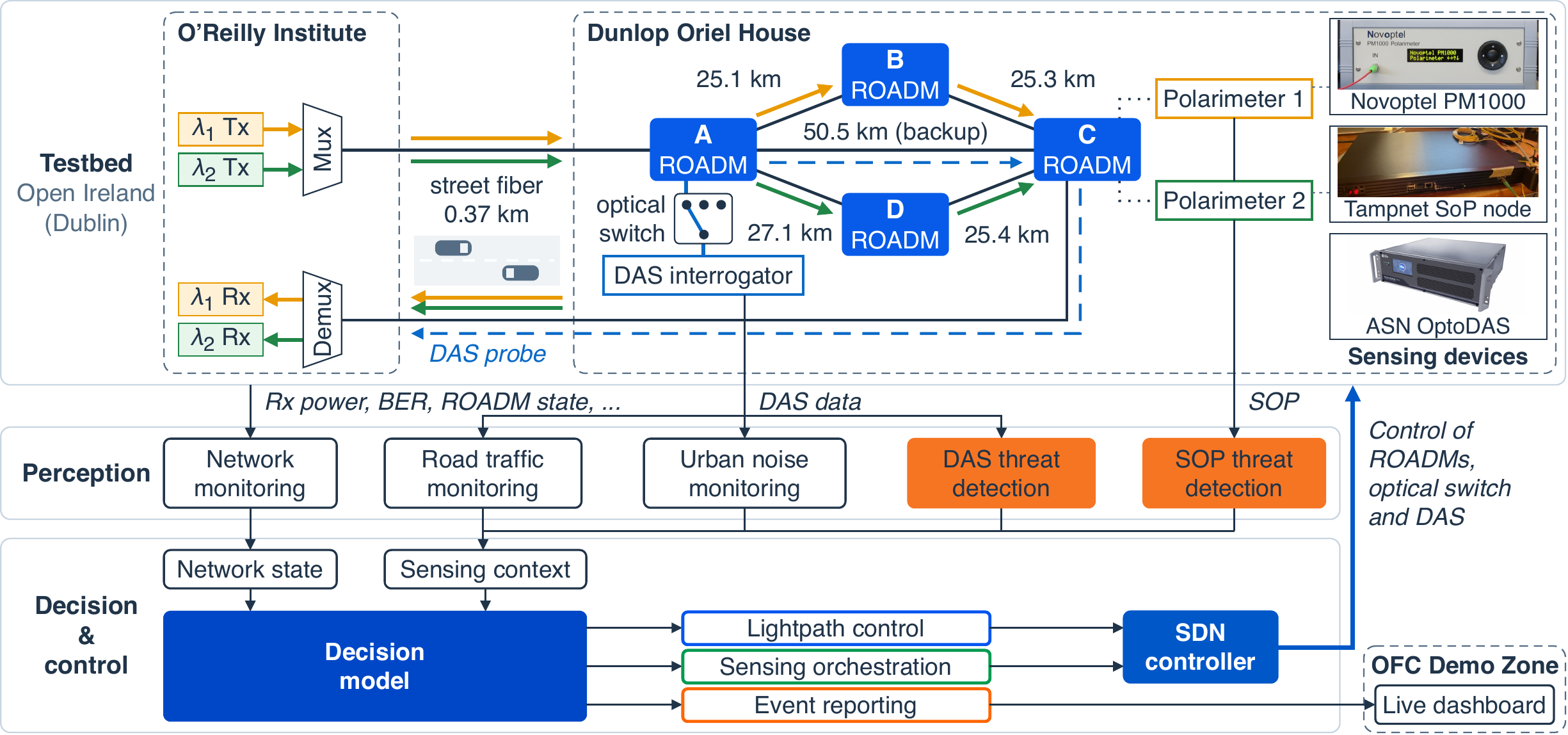}
\caption{Architecture of the sensing-aware control plane on the Open Ireland testbed.}
\label{fig:arch}
\vspace{-2mm}
\end{figure}

In this work, we demonstrate an intelligent sensing-aware control plane that coordinates shared sensing resources and lightpath control on a mesh of four reconfigurable optical add-drop multiplexers (ROADMs) in the Open Ireland testbed (Fig.~\ref{fig:arch}). The system integrates continuous SOP monitoring of two lightpaths with a switchable DAS interrogator that serves both routine monitoring and disturbance investigation. We fine-tune a typed decision model~\cite{decider} to combine sensing observations, link condition and network configuration to jointly select DAS assignments and lightpath protection or restoration actions. Execution feedback allows the DAS to investigate a route vacated by protection and to inform the subsequent restoration.

\vspace{-2mm}
\section{Innovation}
The key innovation of this work is closed-loop orchestration of fiber sensing as a network resource. Using a common, evolving network state, a typed decision model coordinates the assignment of the shared DAS with lightpath protection and restoration. SOP alarms cue targeted DAS observations, while bit error rate (BER) margin and received-power changes inform whether protection should precede localization. Execution feedback updates the network state, allowing subsequent decisions to account for how earlier actions changed routing and the available observations.

\noindent\textbf{System architecture:} Figure~\ref{fig:arch} shows the sensing and control architecture on the Open Ireland testbed. Two lightpaths, \lone\ (A--B--C) and \ltwo\ (A--D--C), traverse the network and share a backup path, A--C. Polarimeters P1 and P2 at node C continuously monitor SOP variations on their respective working lightpaths. A DAS interrogator connects through an optical switch at node A, with bypass filters enabling interrogation through intermediate ROADMs along either working route. The routine DAS assignment covers the A--C span and the 0.37~km inter-laboratory street fiber. The perception layer processes sensing streams and transmission telemetry into sensing context and network state. These inputs feed the decision model, whose outputs drive lightpath control and sensing orchestration through the software-defined networking (SDN) controller.

\noindent\textbf{Perception layer:} The sensing context captures both disturbances affecting the working lightpaths and monitoring needs on the routine DAS route. For SOP threat detection, models based on random forests distinguish twisting, digging and benign sound-induced vibrations from quiet conditions. Class probabilities and alarms are updated every second using the preceding 5~s of measurements. DAS threat detection combines a histogram-based gradient boosting (HGB) classifier with spatial energy analysis to identify and localize disturbances within configured sensing regions. During routine monitoring, a convolutional neural network (CNN) detects vehicle passages on the inter-laboratory street fiber. For urban noise monitoring, the acoustic classifier uses a pretrained Masked Modeling Duo (M2D) model~\cite{m2d} fine-tuned on DAS recordings. The demonstration uses loudspeaker playback of four sound classes. Dog barks, vehicle horns and street music represent everyday urban activity, while gunshots illustrate a public safety monitoring scenario. Only gunshot detections can trigger an alert.

\noindent\textbf{Decision and control:} The decision model is triggered by a sensing alarm, a received-power warning, a new DAS result or the completion of a control action. At each trigger, the controller renders the current sensing context and network state into structured text and queries the typed decision model~\cite{decider}, fine-tuned with low-rank adaptation (LoRA) on labeled decision points from recorded sessions. The controller poses typed questions with predefined answer options: whether to protect or restore each lightpath, whether to retain or change the DAS assignment, and which alert, if any, to issue. The model returns probabilities over these options without generating command text. Protection questions are evaluated first, allowing a protection command to proceed without waiting for the remaining answers. The SDN controller translates selected actions into device commands and feeds execution results back into the network state. Subsequent decisions therefore use the updated routing and sensing configuration: for example, the DAS can investigate a vacated route, and its observations can inform restoration to that route.
\vspace{-2mm}
\section{OFC Relevance}
This demonstration addresses the OFC topics of integrated sensing and communication and AI for optical-network control and automation. It illustrates how traffic-carrying fiber can support environmental monitoring and service protection through coordinated use of shared sensing resources. For researchers and network operators, the interactive testbed provides a practical example of how sensing observations, resource availability and lightpath conditions jointly inform sensing allocation and network reconfiguration.
\vspace{-2mm}
\section{Demo Content and Implementation}
\textbf{Testbed configuration:} The demonstration is implemented in the Open Ireland testbed shown in Fig.~\ref{fig:arch}, using four Lumentum ROADM-20 units with working and backup routes of approximately 50~km. Adtran FSP3000 transponders provide two 10~Gb/s on--off keying lightpaths, \lone\ at 192.3~THz and \ltwo\ at 192.9~THz. At node C, a Novoptel PM1000 polarimeter monitors \lone\ and a Tampnet SOP node monitors \ltwo. An ASN OptoDAS interrogator operates in the C-band at 1536.61~nm (195.1~THz) and coexists with the two lightpaths on the same fibers. A DiCon SX2 32$\times$32 optical switch directs the DAS probe along the routine sensing route or either working route. Three types of disturbance are applied: fiber twisting using a Thorlabs MPC320 motorized polarization controller, manual digging with a shovel around a buried fiber section, and acoustic excitation of short fiber sections using loudspeakers playing vibration tones and urban sounds from UrbanSound8K~\cite{urbansound8k}. The received-power operating point is adjusted to compare lightpath responses at different BER margins. The decision model runs on a single NVIDIA RTX PRO 6000 Blackwell GPU in the laboratory, with a median inference latency of 41~ms for a protection query on one lightpath.

\begin{figure}[t]
\centering
\includegraphics[width=\textwidth]{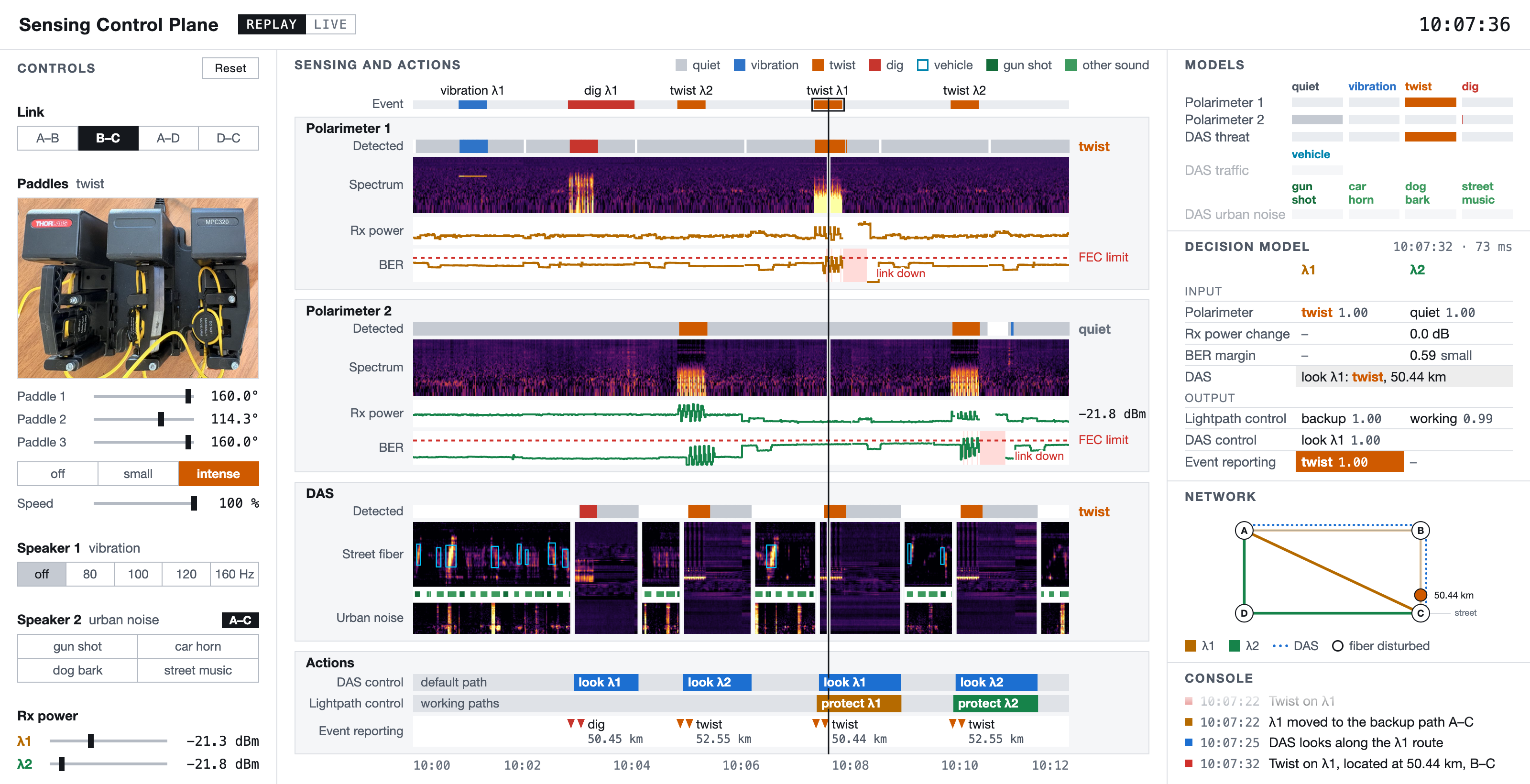}
\caption{Demonstration dashboard in replay mode. Left: disturbance and link controls. Center: recorded sensor traces, event classes and control actions. Right: decision inputs and probabilities, network topology map and event console.}
\label{fig:dash}
\end{figure}

\noindent\textbf{Demonstration procedure:} Figure~\ref{fig:dash} shows the demonstration dashboard. The central panel displays SOP and DAS spectrograms, detected event classes, received power and BER, aligned with a timeline of sensing assignments and control actions. The right-hand panel presents model outputs, decision inputs and option probabilities, alongside a network map showing active lightpaths, the DAS route and localized disturbances. An event console records alerts and control actions. The left-hand panel provides controls for fiber twisting and sound playback, as well as for adjusting the received power of each lightpath.

The demonstration will begin with a guided replay of recorded experiments, which introduces the dashboard and the sensing and control sequence. It will then switch to live operation on the testbed in Dublin through the same interface. Attendees can start or stop motorized twisting and set its intensity and speed, play vibration tones or urban sounds, including gunshots that raise an alert, and set the BER margin of a lightpath through its received power. A live video feed will show the polarization controller moving beside the corresponding sensor measurements and control actions. By repeating a disturbance under different settings, attendees can explore how the observed conditions change the DAS assignment and the protection or restoration of a lightpath.

\vspace{-3mm}
\section*{Acknowledgments} This work was supported by Research Ireland grants 18/RI/5721 (OpenIreland), and the Intent and Context-aware Optical Network (ICON) project funded by the European Union's Horizon Europe program, grant agreement 101189703.

\end{document}